\documentclass{article}

\usepackage{arxiv}

\usepackage[utf8]{inputenc} 
\usepackage[T1]{fontenc}    
\usepackage{hyperref}       
\usepackage{url}            
\usepackage{booktabs}       
\usepackage{amsfonts}       
\usepackage{nicefrac}       
\usepackage{microtype}      
\usepackage{lipsum}
\usepackage{fancyhdr}       
\usepackage{graphicx}       
\graphicspath{{media/}}     
\usepackage{natbib}
\usepackage{svg}
\usepackage{makecell}

\title{From Software Engineer to Vibe Coder:\\ How
LLMs are Redefining Computer Programming
}

\author{
  Tailia Malloy, Tegawend\'{e} F. Bissyand\'{e} \\
  Interdisciplinary Centre for Security, Reliability, and Trust \\
  University of Luxembourg \\
  Luxembourg, Luxembourg\\
  \texttt{\{tailia.malloy, tegawende.bissyande\}@uni.lu} \\
}

\begin{document}
\maketitle

\begin{abstract}
This perspective article reframes computer programming in response to multi-modal large language model (MLLM) coding agents. Past definitions of the programmer emphasized analytical reasoning, pattern recognition, and logical understanding, and these definitions shaped how software engineers are educated and how teams organize their work. Earlier shifts in software engineering, such as the move from machine code to high-level languages, changed which skills were valued, but they did not displace the human author of the program. We argue that MLLM coding agents are different in kind, not only in degree, and that the rise of vibe coding makes this difference clearly visible. Vibe coding has introduced new concerns about security, maintainability, and accountability. We propose the Cognitive Software Engineering (CogSE) framework that provides a novel research agenda by grounding AI coding tools in cognitive science. The concrete contributions of this article are an analysis of the dimensions along which MLLM coding agents differ in kind from earlier tools, and the CogSE framework itself, which operationalizes reasoning understanding prediction through instance-based cognitive modeling. The article is intended for researchers and practitioners working in software engineering education, automated program generation, and human-AI interaction.
\end{abstract}


\section{Introduction}
We argue for a re-framing of computer programming in light of AI-assisted development and the popularization of practices such as vibe coding. Our aim is not to claim that programming has become intellectually simpler, nor to advocate for no-code design as a replacement for engineering. We instead argue that without a clear account of the human contribution, the role of the developer will be misread by employers, educators, and policymakers. Several large firms have announced hiring freezes and layoffs that they attribute to AI-driven productivity gains. We contend that these decisions rest in part on an incomplete picture of how humans and AI agents share the task of producing software, and on assumptions that will need revision as multi-modal coding tools become standard. 

By vibe coding we mean a development practice in which the programmer specifies intent using a multi-modal interface, including natural language, audio, video, or images, and accepts AI-generated code with little or no direct inspection of the source \citep{karpathy2025vibe}. Defined this way, vibe coding is distinct from prompt-based programming, in which the developer still reads, edits, and takes authorship of the generated output, and from no-code and low-code development, which constrain generation to a curated library of components. The claim that MLLM coding agents are different in kind, and not only in degree, rests on four dimensions that separate them from earlier tooling. They exhibit autonomy, planning and executing multi-step changes across a code-base without per-step approval. They are multi-modal, accepting specifications as screenshots, diagrams, audio, and video rather than only as text. They invert task delegation, with the human supervising work that the machine performs rather than the machine completing fragments that the human authors. Finally, they reduce the visibility of human authorship, since the link between an individual's reasoning and code is no longer recoverable. Earlier abstraction shifts, from machine code to compilers to integrated development environments, have not produced the same dimensional change.

We see a productive way forward in the future of human-AI interaction in software development arising from a grounding in cognitive science. Cognitive-modeling work has shown that generative AI can be used to construct memory-like representations \citep{malloy2024applying} that predict human behavior \citep{wu2024cognitive,wu2025llm} and that improve outcomes in decision tasks involving human partners or learners \citep{malloy2025training}. Relying on models that predict the mechanisms underlying human learning and judgment can improve how AI systems amplify human strengths and compensate for human limits \citep{gonzalez2025cognitive,gonzalez2026towarda}. Existing research on the human side of automated programming has concentrated on code summarization, review, and automated patch generation \citep{tian2020evaluating}. We believe a similar emphasis on cognitively grounded design is needed for software engineering and programming education, especially in settings where teaching capacity is constrained, as in many universities of the Global South \citep{bissyande2014bootstrapping}. 

The research gap we address is therefore not how to teach with, or build interfaces around, existing AI coding tools, but how the AI coding agent itself should be cognitively grounded. Current agents are tuned to aggregate human preferences and expose, at best, post-hoc rationalizations of code they have already produced, holding no model of the individual developer they work with. We argue instead that a coding agent should be built around a validated computational model of its specific human collaborator, so that it forms explicit, testable predictions of how that developer reasons, what they will understand, and what they will learn, and uses those predictions to shape the reasoning it makes observable to them. Specifying how this cognitive grounding can be designed into the agent itself, rather than added to the curriculum or the prompt around it, is the gap this article sets out to close.

To that end, we introduce the Cognitive Software Engineering (CogSE) framework that provides an agenda drawing on cognitive science to study how humans code, reason, and learn while programming. CogSE seeks to augment AI code generators with principled accounts of human cognition so that the two parties can collaborate effectively \citep{gonzalez2026toward}. This framework is a direct extension of previous applications of cognitive modeling in AI research \cite{malloy2024applying,malloy2025training,gonzalez2025cognitive,gonzalez2026towarda} into the domain of software engineering. Specifically, this framework presents three research directions that extend these previous applications into the programming domain: code representations in cognitive models, explainable reasoning during code generation, prediction of human learning and behavior.

\section{Related Works}
Foundational work in Human-Computer Interaction and the psychology of programming established that developers comprehend programs by mapping code onto recurring plans \citep{soloway1984empirical}, and that comprehension interleaves top-down and bottom-up model building shaped by expertise and tooling \citep{vonmayrhauser1995program,storey2005theories}. Cognitive systems engineering research has conceptualized human-machine ensembles as joint cognitive systems whose performance depends on mutual predictability \citep{hollnagel1983cognitive}, and research on human factors in automation documented automation bias, misuse, and disuse \citep{parasuraman1997humans}, identifying calibrated trust as the central variable in reliance decisions \citep{lee2004trust}. Guidelines for human-AI interaction \citep{amershi2019guidelines} and studies of complementary team performance \citep{bansal2021does} extend these findings to modern AI systems. CogSE builds on these traditions but differs from existing human-AI collaboration frameworks, human-centered AI, explainable AI, and adaptive Integrated Development Environments (IDEs) in one specific commitment: rather than adapting interfaces or explanations heuristically, it embeds validated computational cognitive models inside the coding agent itself, so that the agent forms explicit, testable predictions of an individual developer's reasoning, learning, and behavior. 

Building on a similar theoretical foundation, more recent studies have investigated human interaction with AI in various contexts. Several studies in software engineering education have explored how LLMs can generate course material for programming classes \citep{pereira2024leveraging}, often using traditional resources as a comparison baseline \citep{khan2025integrating}. Such efforts are useful in the short term, but they leave open the question of how the educational requirements themselves should change once students routinely co-author code with AI agents. Work focused on the human side of AI code generation includes the production of code that humans can read and audit \citep{ouedraogo2025human}. Other studies have motivated curriculum revisions that respond to LLM use \citep{degerli2026revisiting}, with renewed emphasis on supervision, code review, and the writing of programming specifications \citep{kirova2024software}. Recent classroom evidence shows that cognitive forcing strategies, designed to slow students down before accepting AI suggestions, change how incidental learning takes place during programming tasks \citep{tran2026does}. These are valuable steps for course design, but they stop short of specifying how the AI systems themselves should be built and how the human factor should be accounted for. Our concern is that an exclusive focus on adapting curricula to existing tools risks training students to vibe code rather than to collaborate with AI in a principled way. 

Beyond education, the integration of LLM coding agents reshapes how software teams operate. Studies of organizational LLM use describe shifts in collaborative practices \citep{o2025understanding}, and prompt-engineering experiments suggest that explicit role assignments improve coordination among LLM agents and their human collaborators \citep{guo2026embodied}. We view this line of work as important, but again limited by its reliance on prompting as the primary lever. Our goal is to design AI systems that are cognitively aware of their collaborators rather than nudged through external prompts. Foundation Model Powered Software (FMware) studies analyze generated software with respect to performance, deployment, and integration with existing pipelines \citep{zhang2026software}, and \citet{hassan2024fmware} document the engineering gap between demonstration-level FMware and production systems, in particular reliability, prompt engineering, agent orchestration, and compliance. 

A growing body of work foregrounds trust, multi-agent systems, and cognitive biases in AI-generated software. \citet{roychoudhury2026agentic} argue that future programming workflows will move from a focus on scale to a focus on trust between humans and AI agents. \citet{he2025llm} survey LLM-based multi-agent systems for software engineering and argue that specialized, collaborating agents can scale to complex projects. Studies of student behavior reveal patterns that complicate this picture. \citet{hak2025observing} report a pseudo-apprenticeship pattern in which novices observe LLM-generated solutions without engaging in independent problem solving, while \citet{prather2024widening} document a widening gap between students who exploit AI tools effectively and those who do not. \citet{kim2026fallacy} describe the LLM fallacy, an attribution bias in which users credit AI-assisted output to their own competence. These findings motivate the cognitive software engineering framework we develop in Section~\ref{sec:framework}, since they show that the design of the AI partner shapes not only productivity but also what users learn and how they reason. 

The shift from writing code to supervising it moves the burden of finding defects onto developers who did not author the code they evaluate. An early audit found that roughly 40 percent of the programs GitHub Copilot generated for security-relevant scenarios were vulnerable \citep{pearce2022asleep}, and in a controlled study, participants with access to an AI assistant wrote less secure code while being more likely to believe that it was secure \citep{perry2023users}. The evidence is not uniform: for students writing low-level C code, LLM assistance raised the rate of critical security bugs by no more than 10 percent over unassisted controls \citep{sandoval2023lost}. 

Agentic workflows add a temporal dimension to the problem. \citet{rajput2026trajectory} observe that coding agents can traverse hundreds of intermediate code states before submitting a solution, and introduce the Security Debt Line Integral, which accumulates static-analysis risk each time an agent reaches a new best test pass ratio, so that security findings are measured along the agent's trajectory rather than only in its final artifact. Across SWE-bench, ProgramBench, and MirrorCode artifacts, runs on the same task differ in their scores, and findings introduced with an agent's first implementation can persist through later edits, although the authors stress that these are scanner findings rather than validated vulnerabilities. Provenance is similarly difficult to establish. \citet{benedicte2026low} show that coding agents asked to rearchitect copyleft Python projects from the ground up, with the original source in their working copy, mostly produce rewrites below 25 percent JPlag similarity that still pass a fixed behavioral harness, and that run-to-run variation dominates project and agent effects, so a single low similarity score is weak evidence that a rewrite is independent of its source. These studies suggest that automated measures alone cannot certify agent-generated code, and that recognizing defects and risks in code one did not write is becoming a central software engineering skill.

A second line of work asks whether coding agents can monitor and justify their own reasoning. Chain-of-thought prompting elicits intermediate steps that improve performance on multi-step reasoning problems \citep{wei2022chain}, but these steps need not reflect how an answer was produced, since models can give plausible explanations that omit the features actually driving their predictions \citep{turpin2023language}. Energy-Based Transformers instead treat extended inference, analogous to human System 2 thinking, as the minimization of a learned energy function that verifies candidate predictions \citep{gladstone2025energy}. Noting that even large reasoning models struggle in agentic programming tasks that require sustained, iterative interaction with a development environment, \citet{malloy2025pipeline} propose a framework for assessing the metacognitive reasoning of Energy-Based Transformers during code generation. Its core is a feedback-aware inference mechanism that scales the number of forward passes according to external feedback, with an optional human-in-the-loop mode in which programmers control the depth of deliberation. \citet{malloy2026metacognitive} extend this direction with MERITED, which pairs an Instance-Based Learning (IBL) model with an Energy-Based Transformer and treats the allocation of inference-time computation as a metacognitive task: predicting how difficult a problem will be before attempting it, then allocating computational resources based on that prediction. 

Whether models possess metacognition at all is debated: behavioral tests suggest that recent frontier LLMs can assess and use their own confidence, but that this ability is limited in resolution, context dependent, and qualitatively different from human metacognition \citep{ackerman2026evidence}. On the human side, programming education research has examined how learners monitor and regulate their own problem solving \citep{prather2020what}. These efforts locate self-assessment in either the model or the learner. CogSE asks instead whether an agent can anticipate how a particular developer will evaluate its output, which requires a model of that developer's learning and not only of the agent's own uncertainty.

Anticipating how a developer will evaluate and use an agent's output is a prediction problem, and developers' self-assessments are an unreliable basis for it. In a randomized controlled trial, experienced open-source developers expected early-2025 AI tools to cut their completion times by 24 percent, yet took 19 percent longer when the tools were allowed and still believed afterward that they had been sped up \citep{becker2025measuring}, whereas an earlier controlled experiment found that developers completed a standalone programming task 55.8 percent faster with GitHub Copilot \citep{peng2023impact}. A follow-up study of open-source developers using late-2025 tools found some evidence of a speedup, but its authors judged the estimate unreliable because developers increasingly declined to take part, or withheld tasks, rather than work without AI \citep{becker2026changing}. 

Several modeling traditions address this prediction problem. Cognitive tutors, including a tutor for LISP programming, traced learners' actions against production-rule models of the target skill \citep{anderson1995cognitive}, and knowledge tracing estimates the probability that a learner has mastered each skill from the sequence of their correct and incorrect attempts \citep{corbett1994knowledge}. Deep knowledge tracing models student learning with recurrent neural networks that do not require explicitly encoded domain knowledge \citep{piech2015deep}, and Code-DKT extends it to programming by incorporating code2vec representations of student submissions, which improves predictions of whether a student will succeed on the next attempt \citep{shi2022code}. 

In AI-assisted programming, telemetry-based models predict whether a developer will accept a code suggestion \citep{mozannar2024show}, and a taxonomy of programmer activities exposes the time developers spend verifying suggestions \citep{mozannar2024reading}. A more recent perspective uses LLMs as simulated participants that reproduce several classic findings from human-subject research \citep{aher2023using}, or fine-tunes them on trial-by-trial data from 160 psychological experiments to predict the behavior of held-out participants better than existing cognitive models \citep{binz2025foundation}, although the conditions under which such simulations can stand in for human participants remain debated \citep{dillion2023can}. What these approaches leave implicit is how a developer's memory of specific past cases shapes the next decision.

Instance-Based Learning Theory makes this process explicit. Decisions are made by retrieving past experiences, weighting them by their memory activation and similarity to the current situation, and blending their outcomes \citep{gonzalez2003instance,gonzalez2011instance}, a mechanism that captures how people learn from repeated binary choices with outcome feedback \citep{lejarraga2012instance}. IBL models have predicted human phishing detection as a sequence of decisions from experience \citep{cranford2021modeling}, and \citet{malloy2025improving} used an IBL model to trace each trainee's email classifications, select the training examples predicted to most improve their detection, and prompt an LLM to write feedback based on the model's predictions, which significantly improved trainees' classification decisions. The same study found that the most difficult emails to detect were written by humans and then edited and stylized using code generated by an LLM. Judging whether an email is a phishing attempt and judging whether a code snippet contains a bug share a common structure: both are repeated binary classifications of complex artifacts, learned from feedback, that depend on recognizing similarity to past cases. 

The predictive success of IBL models depends on how instances are represented. Comparisons of LSA, GloVe, and BERT representations of email text in IBL models suggest that off-the-shelf semantic representations may not reflect how people encode and recall messages, whereas representations that incorporate the contextual meanings people assign to emails predict human responses with high accuracy \citep{xu2022modeling,xu2026analyzing}. Generative AI models can supply such representations to cognitive models of learning and decision making \citep{malloy2024applying}, and recent extensions of IBL compute similarity in a learned embedding space rather than over symbolic attributes \citep{poovendran2026aibl}.

Code is a natural candidate for the same treatment. Source code is repetitive and predictable enough to be modeled with statistical language models \citep{hindle2012naturalness}, and machine learning research has produced many representations of code \citep{allamanis2018survey}, from embeddings of paths through abstract syntax trees \citep{alon2019code2vec} to models pre-trained jointly on programming and natural language \citep{feng2020codebert}. These representations support automated bug detection \citep{pradel2018deepbugs} and the prediction of patch correctness in program repair \citep{tian2020evaluating}, but they are optimized to predict properties of code rather than the judgments of the people who read it. Studies of human bug finding indicate what a developer-aligned representation would need to capture. Skilled programmers debug more effectively than novices largely because they comprehend the program more readily \citep{gugerty1986debugging}, eye-tracking studies associate how reviewers initially scan code with how quickly they find its defects \citep{uwano2006analyzing,sharif2012eye}, and the neural representations of code review and prose review become less differentiated as expertise grows \citep{floyd2017decoding}. 

Finding defects remains the main motivation for modern code review even though reviews turn out to be less about defects than developers expect \citep{bacchelli2013expectations}, and debugging remains difficult for novices to learn and for educators to teach \citep{mccauley2008debugging}. Automated assessments of code have been aligned with human judgments of static properties such as readability \citep{ouedraogo2025human}, whereas bug recognition is a skill that developers acquire from feedback over repeated experience. Existing work thus provides representations that predict properties of code, data-driven models of learner performance, and descriptive accounts of how developers find defects, but leaves open whether these strands can be combined in a cognitive model of individual learning. This raises the question that motivates the experimental contribution of this article: can an IBL model operating over representations of programming code simulate and predict human-like learning and decision making in software engineering settings? We address this question below through simulations in which an IBL model learns from feedback to detect bugs in Python code.

\section{AI in Computer Programming}\label{sec:ai-programming}
The five families of modalities for producing code with AI systems are text, image, audio, video, and fully multi-modal input. Text-based interaction covers code prompts, documentation, automated bug fixing, and template generation, with competition-level code generation \citep{Li2022AlphaCode} and multi-turn program synthesis \citep{Nijkamp2023CodeGen} as representative results. Image input supports UI-design-to-code, diagram interpretation, and UML-to-code workflows, as in GUI screenshot-to-code generation \citep{Beltramelli2017Pix2Code} and GUI prototyping from mock-ups \citep{Moran2018ReDraw}. Audio enables voice commands, speech-to-code, and audio code explanations \citep{Nowrin2024Voice,Zan2023VoiceJava}, while video supports demonstration-driven development such as policy code generated from video instructions \citep{Xie2025RoboticProgrammer}. Fully multi-modal coding combines these channels, as in narrated video to code \citep{Zhao2025VinciCoder,Jiang2025VisCodex}. A complete table summarizing the use cases, novel software engineering skills, training difficulty, and representative research is included in the supplementary materials (Supplementary Table 1). 

Fully multi-modal coding is the most demanding because the engineer must synthesize information across text, images, audio, and video while also evaluating AI reasoning, coordinating collaboration with the agent, and exercising design judgment. Overall the difficulty of skill development rises from low to high as engineers move from text-only interaction toward richer multi-modal forms of AI-assisted programming. The low, medium, and high training-difficulty ratings in Supplementary Table 1 reflect the authors' interpretation, based on the conceptual distance between each novel skill and established software engineering practice, rather than direct empirical measurement; validating these ratings against observed training outcomes is itself a research task within the agenda we propose below. 

LLM coding agents have become multi-modal in practice, although usually only for still images rather than video. Recent releases in the Google Gemini, Claude Opus and Sonnet, and GPT model families illustrate this trend. The internal mechanics of these models remain partly opaque, but recent comparisons of MLLM coding agents indicate how visual reasoning is folded into the generation process. The pattern that emerges is that most current systems summarize or compress visual content into a textual form, which is then reasoned over by the underlying text model. Image-text coding is therefore still at an early stage, and there is room for architectures that do not reduce other modalities to text before reasoning over them \citep{Zhao2025VinciCoder,Jiang2025VisCodex}. 

The remaining modalities, audio, video, and combinations of three or more channels, follow a similar pattern. Many current chatbots that accept audio first transcribe the input, reason in text, and use text-to-speech to render the response, with errors at each stage that can derail downstream code understanding \citep{Havare2026LostTranscription}. Early voice programming work \citep{Nowrin2024Voice,Zan2023VoiceJava} suggests that direct integration of audio into the reasoning process is feasible, though not yet standard. Video-based coding has been explored for robotic manipulation, where policy code is generated from video instructions \citep{Xie2025RoboticProgrammer}. Closer integration of modalities inside the model, rather than as pre- and post-processing wrappers, is consistent with how human developers process auditory and visual information alongside text rather than after translating it. 
 
\section{Cognitive Software Engineering Framework}\label{sec:framework}
\begin{figure}[t!]
\includegraphics[width=\textwidth]{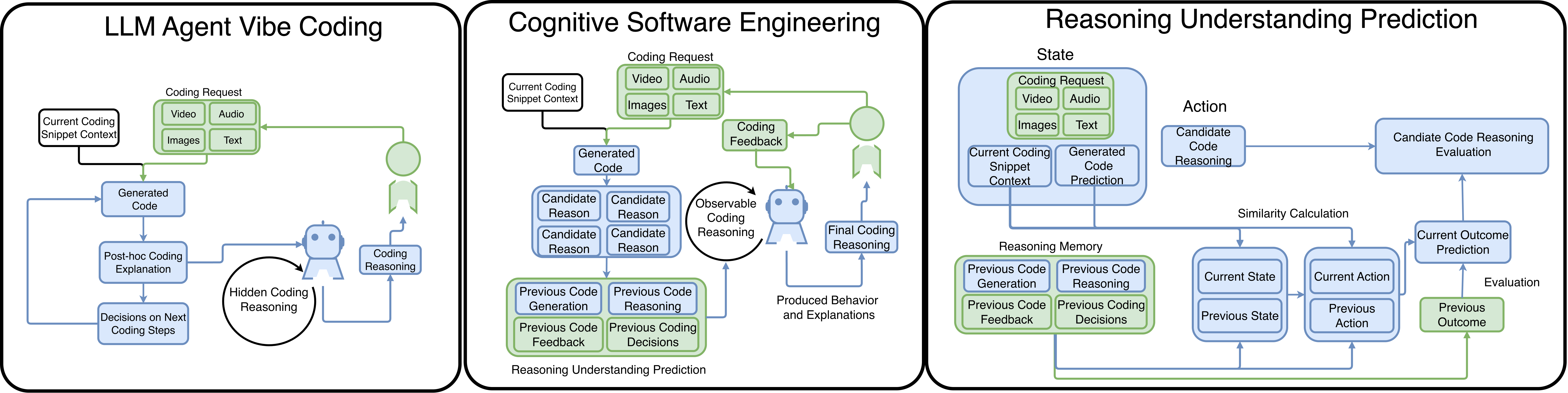}
\caption{\textbf{Left:} Existing LLM agent vibe coding, where hidden coding reasoning drives autonomous decisions on the next coding steps and the developer is shown only the generated code together with a post-hoc explanation of the work. \textbf{Middle:} Our proposed Cognitive Software Engineering framework, where observable coding reasoning is produced step by step by generating multiple candidate reasons and selecting among them. \textbf{Right:} Detailed description of the reasoning understanding prediction module that grounds this selection in a model of the individual developer.}
\label{fig:Diagram}
\end{figure}

Figure \ref{fig:Diagram} contrasts current LLM agent vibe coding platforms (left) with our proposed CogSE framework (middle) and the reasoning understanding prediction module that grounds it (right). The left panel depicts how current platforms such as GitHub Copilot, Cursor, Claude Code, and others operate: they take a multi-modal coding request together with the current coding snippet context, generate code, and autonomously iterate on decisions about the next coding steps. The reasoning that drives those decisions is internal to the model and never exposed to the developer, who instead receives the generated code accompanied by a post-hoc explanation of the work. The developer therefore sees a description of what the agent did, but not an interpretable account of why each individual choice was made.

Our proposed framework, shown in the middle panel, behaves differently. Rather than committing to a single hidden chain of reasoning, a CogSE assistant produces observable coding reasoning step by step as the code is generated, by proposing multiple candidate reasons for each coding choice and selecting among them. Instead of returning only the code output with a description of the work, it surfaces interpretable reasoning for the choices being made, for example as code comments or inline documentation attached to the relevant lines, so the developer can follow the rationale at the point of decision rather than after the fact. Critically, the reasoning understanding prediction module chooses which candidate reasoning to surface by predicting whether this specific individual will understand it, on the basis of that user's past interactions, code feedback, and coding decisions stored in the reasoning memory. Where existing agents optimize for autonomous code production and explain themselves afterward to an average user, a CogSE assistant treats the per-developer interpretability of its reasoning as a personalized output of the generation process itself.

Tracing the middle panel in detail, the agent begins from the current coding snippet context, comprising the code, requirements, and surrounding project state relevant to the task, and produces a generated code prediction together with a set of candidate coding reasons, alternative explanations of why that generation is appropriate. These candidates, together with a memory of previous code generation, previous code reasoning, previous code feedback, and previous coding decisions, are passed to the reasoning understanding prediction module, which selects the final coding reasoning that is presented to the developer as observable coding reasoning. The developer responds with coding feedback, which is written back into the memory and shapes future predictions. The right side of the middle panel shows the outcome this loop is designed to produce: human coding decisions and generated coding decisions are coupled so that each compensates for the limits of the other, the complementarity that motivates the framework.

The right panel details the reasoning understanding prediction module, which is grounded in instance-based learning theory \citep{gonzalez2003instance}. The current state, composed of the current coding snippet context and the generated code prediction, and the current action, a candidate code reasoning, are compared through a similarity calculation against the previous states and previous actions stored in the reasoning memory. The previous outcomes associated with the most similar past instances are blended into a current outcome prediction, an estimate of how the developer will interpret and act on the candidate reasoning. This prediction is evaluated against stored previous outcomes to produce the candidate code reasoning evaluation, which determines which of the candidate reasoning is surfaced to the developer. Because the reasoning memory is populated by an individual developer's own feedback and decisions, the module's predictions adapt to that developer over time rather than to an average user, which is the property that distinguishes CogSE from population-level preference tuning.

To make the framework concrete, consider Lilly, a junior developer who joins a team maintaining a large web service and is asked to add rate-limiting middleware to an existing API built on a framework she has not used before. She describes the requirement to a CogSE assistant by voice and attaches a screenshot of the current routing module. The assistant generates the middleware and, rather than returning only the diff with a one-line summary, produces several candidate reasons for its design choices: one explaining the token-bucket algorithm in terms of the queueing concepts Lilly has asked about in earlier sessions, another justifying where the middleware is registered relative to authentication. Its reasoning understanding prediction module, drawing on Lilly's stored interactions, predicts that she will follow an explanation anchored to concrete request traces but is likely to misread an unannotated decorator, so it surfaces the chosen reasoning as inline code comments at the registration site together with a short worked example, rather than as an abstract description. 

Continuing within this example, Lilly accepts the rate-limit values but rewrites the comment explaining the retry header, and that feedback is written into the reasoning memory. When the same assistant later helps a senior engineer refactor the module, it predicts a very different reader, compresses the rationale to a one-line justification with a link to the design decision, and reserves detailed explanation only for the non-obvious interaction with the existing authentication layer. Over successive tasks the per-user predictions track Lilly's growing competence: the explanations shorten as her retention improves, and the coding decisions that a conventional vibe coding tool would have delivered as opaque output instead become a shared record of reasoning that the whole team can review, learn from, and trust.

\subsection{Code Representations in Cognitive Models} 
Earlier work has used visual and textual representations to compare human and machine learning \citep{malloy2024applying}, and to predict human behavior in tasks ranging from network-traffic analysis \citep{dutt2013cyber} to the assessment of social engineering attempts \citep{xu2022modeling,malloy2025improving}. The results of that work suggest that complementary AI in software engineering can be achieved by building systems that account for the mechanisms behind human cognition, and that use this account to produce calibrated predictions of how individual users will behave. We advocate AI systems that combine code representations \cite{tian2020evaluating} integrated into cognitive models \cite{malloy2024applying}, both to evaluate the generated code and to make the reasoning behind it understandable to the human collaborator. The research problem for this direction is the construction of code representations that can serve as states and actions in cognitive models; candidate methods include embedding code, diffs, and explanations into the reasoning memory of Figure \ref{fig:Diagram}; the expected outputs are representation libraries and fitted cognitive models; and evaluation rests on the accuracy with which these models predict held-out developer decisions, for example the acceptance or rejection of generated patches during code review. 

\subsection{Explainable Reasoning during Code Generation} 
Current explanation methods report the intermediate steps of an LLM with little regard for how a human would interpret them. Explanations that humans can use must instead be structured around the processes by which people evaluate information and form judgments, which calls for direct input from cognitive science and psychology. We propose to close this gap by grounding explanation generation in validated cognitive models, so that the explanation produced for a given code suggestion matches the way the developer is likely to reason about it. The research problem here is the selection of reasoning presentations that improve joint performance during generation; the method is the reasoning understanding prediction loop of Figure \ref{fig:Diagram} applied to alternative explanation framings; the outputs are explanation policies conditioned on a model of the individual developer; and evaluation can rely on comprehension accuracy, time-to-decision, and appropriate reliance on suggestions, for instance when an agent must justify a proposed refactoring to a maintainer. 

\subsection{Prediction of Human Learning and Behavior}
Trusting the reasoning of an AI teammate requires that the system be designed with the human user in mind. Common reasoning techniques such as chain-of-thought prompting yield traces that humans find hard to interpret, which produces friction in mixed teams. Recent work integrates traditional computational cognitive models with modern AI architectures, and we propose to extend this line into LLM reasoning. Embedding cognitive models inside the reasoning pipeline lets the AI anticipate how a user will read different explanation strategies, and produces reasoning that is both effective and comprehensible. The research problem for this direction is the prediction of individual learning trajectories from interaction histories; methods combine instance-based and reinforcement learning models of the developer fitted to development environment telemetry; the outputs are calibrated per-user predictions of error, retention, and skill growth; and evaluation compares predicted with observed learning gains, for example for a novice acquiring a new framework with agent assistance. 

\section{Experimentation}\label{sec:experimentation}
To make the proposed Cognitive Software Engineering (CogSE) agenda concrete, we implemented a small instance-based learner for categorizing Python code snippets. The demonstration operationalizes two parts of the agenda developed in Section~\ref{sec:framework}: using code and natural-language representations as states in a cognitive model, and predicting a learner's decisions from experience. It is an exploratory computational demonstration, not a human-subject study and not a validation that an artificial learner reproduces human programming cognition. It extends the use of generative representations in instance-based cognitive models \citep{malloy2024applying,poovendran2026aibl} and the use of IBL to model feedback-driven learning in phishing detection \citep{malloy2025improving} to a synthetic code-categorization task.

\subsection{Task and data}
The task is six-way categorization: label each Python snippet as safe or as one of five bug categories. The dataset contains 1,000 template-generated snippets: 500 safe examples and 100 examples in each of the off-by-one, wrong-operator, wrong-variable, wrong-condition, and missing-return categories. Each buggy template has a corresponding safe version. The code is short and deliberately regular, with a module docstring stating the intended behavior. This controlled dataset makes repeated simulation possible, but it does not represent the diversity or difficulty of production code. However, the short nature of these code snippets makes it challenging for a standard IBL model to learn from cosine similarity of code embeddings, due to the high similarity between all code snippets across categories.

The five categories are not equally frequent: safe examples constitute 50\% of the dataset and each bug category 10\%. Uniform random guessing therefore has expected accuracy $1/6 \simeq 16.7\%$, while the simple always-safe classifier has expected accuracy 50\%. We report both reference points when interpreting accuracy. Runs draw a 100-snippet schedule by shuffling the dataset and taking the first 100 entries; thus there are no repeated snippets within a run's 100 judgments, although snippets and closely related templates recur across runs. For each run, the same schedule is used across the paired conditions.

\subsection{Pre-population and representation comparison}
The first experiment compares code embeddings with embeddings of code accompanied by generated explanations, under three levels of similarity-weight updating. Each of the six conditions was run for 100 independent seeds, with 100 judgments per run (600 condition-runs in total). Before those judgments, the learner's memory was populated with 100 correctly labelled snippets sampled from the 900 examples not appearing in that run's judgment schedule. These examples were used to learn weights in the updating conditions; the resulting weights were frozen during the 100 judgments. The learner received a binary outcome utility after each judgment (1 for the correct category and 0 otherwise), but was not additionally populated with the true category after an error.

The representation conditions were (1) the original source code, including its module docstring, and (2) a text representation comprising the docstring converted to a comment, the code body, and a Gemini-generated explanation. Within each representation, the conditions were Extreme updating (rate 1.0), Large updating (rate 0.1), and No update (fixed equal part weights). All conditions used a base mismatch penalty of 1.0. The exact prompts, vector processing, and weight update rule are documented in the Supplementary Materials.

\begin{table}[t]
\centering
\small
\caption{Accuracy and mean total similarity weight in the pre-population experiment. The final column is the mean sum of the five part weights learned before the judgment phase.}
\label{tab:description-results}
\begin{tabular}{llrrr}
\toprule
Representation & Update & All 100 judgments & Last 50 judgments & Total weight \\
\midrule
Code + explanation & Extreme & 59.58\% & 67.90\% & 157.33 \\
Code only & Extreme & 52.57\% & 59.30\% & 146.99 \\
Code + explanation & Large & 40.07\% & 42.24\% & 16.50 \\
Code only & Large & 37.44\% & 38.92\% & 15.46 \\
Code + explanation & No update & 29.45\% & 31.38\% & 1.00 \\
Code only & No update & 29.71\% & 32.00\% & 1.00 \\
\bottomrule
\end{tabular}
\end{table}

With Extreme updating, the code-plus-explanation condition reached 59.58\% accuracy, compared with 52.57\% for code only. The paired difference across runs was +7.01 percentage points (95\% interval half-width 0.71 points); over the last 50 judgments it was +8.60 points (half-width 1.30). Under Large updating, the corresponding differences were +2.63 points (half-width 1.17) across all judgments and +3.32 points (half-width 1.91) over the last 50. With no weight updating, code plus explanation was 0.26 points lower than code only (half-width 0.41), a difference whose interval includes zero. Thus, in this simulation, descriptions were associated with a larger improvement when weights were updated, especially at the Extreme rate; the data do not establish that the generated descriptions improve human learning.

Updating strength had a larger association with accuracy than representation in this experiment. Relative to No update, Extreme updating improved accuracy by 30.13 points (half-width 1.21) with code plus explanation and by 22.86 points (half-width 1.22) with code only. Large updating improved accuracy by 10.62 (half-width 1.26) and 7.73 points (half-width 1.22), respectively. These contrasts need a mechanistic qualification: the update rule permits the sum of the part weights to grow, and the implementation multiplies the effective mismatch penalty by this sum. The mean total weight was about 157 for Extreme and 16 for Large, versus 1 for No update. Consequently, the update-strength contrasts change both relative part weighting and the effective mismatch penalty; they should not be read as isolating the causal effect of selecting different embedding dimensions.

\subsection{Online learning and prediction agreement}
The second experiment examines a separate, no-pre-population setting. In 100 runs of 100 judgments, an IBL learner began with empty memory and updated its five similarity-part weights online at the Extreme rate (1.0), using its correctness utility from previous judgments. We also compared two predictors of the learner's next category: an IBL predictor using the same code-plus-explanation representation and learning from its agreement with the learner, and a Gemini 2.5 Flash predictor prompted with all prior snippets, the learner's guesses, and feedback on whether each guess was correct. Neither predictor was pre-populated. The LLM received more explicit trial history than the IBL predictor, so this is not a matched-information comparison.

Mean learner accuracy was 36.80\% across all judgments and 41.86\% over the last 50. The IBL predictor agreed with the learner on 46.75\% of judgments overall and 56.52\% in the last 50; the LLM predictor agreed on 41.13\% and 48.42\%, respectively. The paired IBL-minus-LLM agreement difference was +5.62 percentage points (95\% interval half-width 1.34) overall and +8.10 points (half-width 1.89) over the last 50. Agreement is prediction of the simulated learner's response, not correctness against the dataset labels. The learner's mean accuracy remained below the 50\% always-safe baseline, so the rising learning curve should not be taken as evidence of high six-way classification performance.

\begin{figure}[t]
\centering
\includegraphics[width=\textwidth]{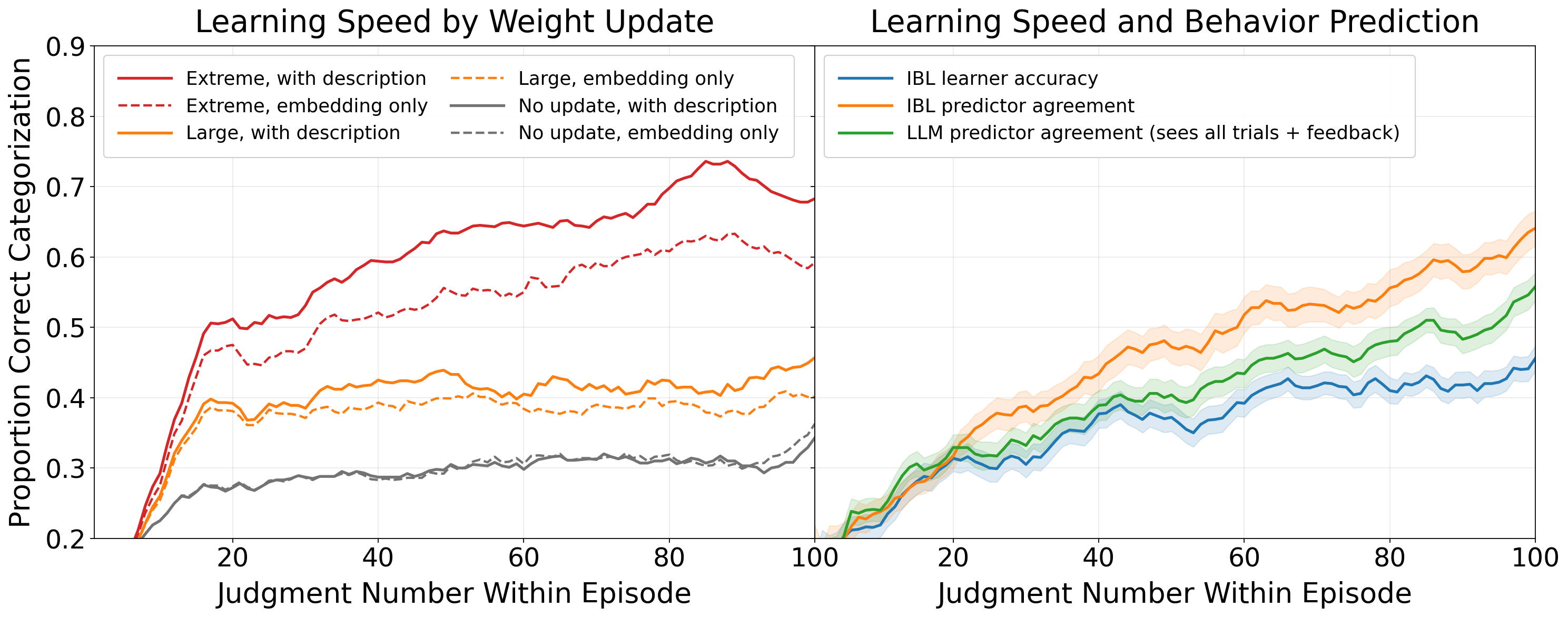}
\caption{Exploratory simulation results over 100 runs of 100 judgments. \textbf{Left:} accuracy after 100 labelled pre-population examples, comparing Extreme, Large, and No update for code-plus-explanation (solid) and code-only (dashed) embeddings. Weights are learned only during pre-population and then frozen. The dotted line marks uniform six-class chance (1/6); the class-prior always-safe baseline is 50\%. \textbf{Right:} learner accuracy and IBL/LLM predictor agreement in a distinct experiment with no pre-population and Extreme online weight updating. Shading is mean $\pm$ one standard error across runs. All curves show a trailing 10-judgment rolling mean.}
\label{fig:experiment-results}
\end{figure}

Figure~\ref{fig:experiment-results} places the two studies side by side for reference, but their conditions differ: the left panel has labelled pre-population and frozen weights, whereas the right panel begins with empty memory and updates online. The left panel shows condition means; the right panel shows means with one standard error across runs. In both panels, the displayed curves use a trailing 10-judgment rolling mean. The dotted line on the left is uniform six-class chance, not the majority-class baseline.

These results provide a worked example of how representation choices and experience can be tested inside a cognitive model, connecting the code-representation and learning-prediction directions in Section~\ref{sec:framework}. They do not yet test CogSE with developers, compare model predictions against human trial data, or demonstrate that exposing the model's reasoning improves programming outcomes. The controlled templates, potential information about intended behavior in generated descriptions, and class imbalance all limit generalization. A next empirical step is to collect human judgments and feedback on code tasks, then evaluate the model on held-out participants and code templates before using its predictions to adapt an AI coding agent.
\section{Discussion} 
Programming has always been entangled with the tools used to perform it. The early human contribution centered on a close connection with the hardware and the low-level software that ran on it, and that contribution has been recast many times as new layers of abstraction have appeared. We see the essence of human coding as problem-solving through abstraction and communication, paired with an understanding of how the resulting software behaves in the world. Coding has always meant understanding a problem deeply, designing a procedure that solves it, and expressing that procedure in a formal language. 

Even when most of the code is produced by AI, several human contributions persist. Programmers learn new domains and frameworks rapidly from limited examples and bring lived experience to bear on the decisions they make. They reason causally and systemically, anticipating how a change in one part of a code-base propagates to others, to users, and to the institutions that depend on the software. They exercise ethical and social judgment, recognizing that decisions about user data or production incidents involve values and responsibilities that no model is currently positioned to weigh. 

Software development has always been collaborative, and how teams and curricula are structured reflects that fact. The shift in what programmers do will therefore reshape both how engineers are trained and how teams are organized. Building a large system requires communication with other people and the resolution of conflicting goals, perspectives, and beliefs about institutional impact. Human programmers excel at natural-language explanation, negotiation, and teaching, all of which sustain code review and knowledge transfer across teams. 

Humans also set the purpose of the software. They decide why a function is needed, who it serves, and how its operation should be interpreted. Most current models are not embodied in the physical world, so their effects are mediated by the systems and environments humans place them in. By supplying vision and purpose, programmers contribute the long-horizon judgment that weighs trade-offs going beyond the completion of a particular function. However, we argue for a paradigm where humans are, both in training and practice, integrated into the understanding of generated code at a level that allows for assurances of safety and compliance with human defined objectives. 

\subsection{Conclusion} 
Software engineering has evolved with each new generation of tools, but the human role has remained central. Punch cards, structured programming, and modern IDEs each automated tedious work while leaving room for human creativity. AI coding agents are another step in that progression. Vibe coding offers high productivity, and it also raises serious questions about what it means to be a programmer. We have argued that the answer lies in defining coding around human strengths rather than ceding them. Cognitive science offers a route to AI tools that reason in ways developers can follow, and that produce output aligned with human values. In such a setting, software engineering remains a human-centered craft. Developers continue to set goals, apply judgment, and drive innovation, while AI shifts much of the routine work of coding into a delegation-oriented activity. The work of understanding and shaping complex systems remains a human task. 

Several research dimensions need attention as the CogSE agenda matures. Trust frameworks are needed to ensure that AI agents act reliably and safely as members of engineering teams \citep{roychoudhury2026agentic}. Multi-agent architectures will support scalable autonomous coding only if they include coordination strategies and interfaces that keep humans in the loop \citep{he2025llm,guo2026embodied}. Educators and tool designers should counter patterns such as pseudo-apprenticeship \citep{hak2025observing} and the LLM fallacy \citep{kim2026fallacy} through curricula and interfaces that encourage critical engagement with AI-generated code and that help learners calibrate their own competence \citep{prather2024widening}. CogSE addresses these concerns by grounding AI tools in validated cognitive models, by fostering human-AI complementarity, and by ensuring that AI augments rather than diminishes human responsibility for software.

We close with a concrete road-map of open questions. For code representations: which embeddings of code, commit differences, and explanations support similarity judgments that match human judgments of relevance? For explainable reasoning: which explanation framings measurably improve appropriate reliance during, rather than after, generation? For behavior prediction: how much interaction history is needed before per-user predictions outperform population-level baselines, and how should predictions degrade for new users? For complementarity: under which task allocations do mixed human-AI teams outperform both fully manual and fully delegated workflows on code quality, debugging success, learning gain, and trust calibration? Answering these questions requires longitudinal studies of developers working with instrumented CogSE agents, which we see as the immediate empirical program for this agenda.

\section*{Conflict of Interest Statement}
The authors declare that the research was conducted in the absence of any commercial or financial relationships that could be construed as a potential conflict of interest.

\section*{Author Contributions}
Tailia Malloy: Conceptualization, Investigation, Methodology, Project Administration. Tegawende F. Bissyande: Funding Acquisition, Project Administration, Supervision, Validation. 

\section*{Funding}
This research was funded by the University of Luxembourg Interdisciplinary Center for Security, Reliability and Trust and the Luxembourg Competence Hub in Research in Cybersecurity and Cyber Defence (CyberHub)research project entitled "Sovereign, Browser-side Defence against AI-Generated Multi-modal Social Engineering (BeeAgent)". This research was supported by Google.org through the provision of Google Cloud Platform credits used to conduct our experiments. 

\bibliographystyle{arxiv}  
\bibliography{arxiv}  

\appendix
\section{Supplementary Materials}\label{sec:supplementary}
\setcounter{table}{0}

\subsection{Supplementary Table 1: Modalities and associated skills}
The table below expands the modality overview in Section~\ref{sec:ai-programming}. Its training-difficulty column is a qualitative author assessment of the conceptual distance from established software-engineering practice, not a measured learning outcome.

\begin{table}[ht]
\centering
\scriptsize
\caption{Illustrative programming modalities, associated skills, and representative work. Difficulty ratings are conceptual, not empirical.}
\label{tab:supp-modalities}
\begin{tabular}{p{0.13\textwidth}p{0.2\textwidth}p{0.2\textwidth}p{0.08\textwidth}p{0.15\textwidth}}
\toprule
Modality & Example use & Additional engineering skill & Difficulty & Representative work \\
\midrule
Text & Specification-to-code, code completion, repair & Assess generated changes against requirements; review and test code not authored directly & Low--medium & \makecell{\cite{Li2022AlphaCode} \\ \cite{Nijkamp2023CodeGen}}\\
Image & Screenshot-, mock-up-, or diagram-to-code & Interpret visual constraints and relate them to code structure and behavior & Medium & \makecell{\cite{Beltramelli2017Pix2Code} \\ \cite{Moran2018ReDraw}} \\
Audio & Voice-driven programming and spoken explanations & Translate conversational requirements, resolve ambiguity, and verify transcription & Medium & \makecell{\cite{Nowrin2024Voice} \\ \cite{Zan2023VoiceJava}} \\
Video & Demonstration-driven code or policy generation & Infer temporal relationships and procedural intent from observed behavior & High & \makecell{\cite{Xie2025RoboticProgrammer}} \\
Multimodal & Joint use of narration, video, images, and text & Reconcile information across modalities, track provenance, and coordinate with an autonomous agent & High & \makecell{\cite{Zhao2025VinciCoder} \\ \cite{Jiang2025VisCodex}} \\
\bottomrule
\end{tabular}
\end{table}

\subsection{Synthetic dataset and sampling}
The dataset generator creates five families of paired examples for integer parameters $i=1,\ldots,100$. Each family contains one safe and one buggy function for each value of $i$, yielding 200 examples per bug family and 1,000 examples overall. In an off-by-one example, for instance, the intended sum from zero through $i$ is paired with an implementation that stops before $i$. The other families substitute an addition for multiplication, use the wrong parameter, change $\geq$ to $>$, or compute a value without returning it. The docstring states the intended behavior and is retained in the source-code representation.

For each run, the schedule is generated by repeatedly shuffling all snippets with a seeded pseudorandom generator and taking the requested number of items. At 100 trials, all judgments in one run therefore come from a single shuffled pass without replacement. In the pre-population experiment, 100 additional snippets are sampled from examples absent from that run's schedule; this prevents exact snippet overlap between pre-population and judgment phases, but not overlap between paired safe/buggy templates or generalization to independently authored code. Conditions within a run use the same schedule and pre-population sample. The base seed is 42; run $r$ uses schedule seed $42+2(r-1)$ and learner seed one greater. The pre-population sample is drawn with pseudorandom seed $42\times1000+r$.

\subsection{Description generation}
For each of the 1,000 snippets, the module docstring is converted to a leading Python comment and the code body is sent to the Vertex AI \texttt{generateContent} API using the model identifier \texttt{gemini-2.5-flash}. The prompt asks for a two- or three-sentence description that states the purpose in the comment and describes inputs, operations, and return values; it explicitly requests no correctness or defect judgment. Output is constrained to a JSON object with one string field, \texttt{explanation}. The request sets temperature to 0, disables the model's thinking budget, and caps output at 400 tokens. If the returned description contains a term from a lexical list of verdict-like words, it is rejected and retried at temperatures 0.4 and 0.8. This filter reduces overt verdict language but cannot guarantee that the descriptions are semantically neutral.

The representation used in the description conditions concatenates the commented version of the docstring, the code body, and an \texttt{Explanation:} field containing the generated description. Thus the representation is code plus a natural-language account, not the explanation alone. The code-only condition embeds the original source, including its docstring. The intended behavior available in the docstring may make some defects easier to identify in either representation, and generated explanations can restate that information. The word filter is not a test for this form of information leakage; comparisons involving descriptions should therefore be interpreted as representation comparisons, not evidence that explanations are label-free.

Descriptions are generated once per unique source and reused across runs and conditions. The CSV cache records the snippet identifier, category, commented source, description, model alias, and a hash-derived prompt identifier. The cache is matched against the source and prompt before reuse. No human-written explanation or human explanation rating was used.

\subsection{Embedding API and similarity construction}
Source and combined-text representations are embedded with Vertex AI's \texttt{gemini-embedding-001} model using task type \texttt{SEMANTIC\_SIMILARITY}. The saved vectors have 3,072 dimensions. Requests are batched in groups of at most 250 texts. The program obtains short-lived access tokens from Google Application Default Credentials and reads the project and location from environment variables; credentials are not embedded in the code or results. The endpoint and model identifiers are recorded in the experiment configuration and caches. Embeddings are cached separately for source code and code-plus-explanation text so repeated conditions do not require repeated embedding requests.

Each vector is divided in order into five contiguous, near-equal segments (two of 615 dimensions and three of 614). For segment $j$, the raw cosine similarity $c_j$ is transformed to $s_j=(\mathrm{clip}(c_j,-1,1)+1)/2$, placing similarity in $[0,1]$. Given non-negative part weights $w_j$, the model's code similarity is the normalized weighted mean
\[
S(x,y)=\frac{\sum_{j=1}^{5} w_j s_j(x,y)}{\sum_{j=1}^{5} w_j}.
\]
Initially each part has weight 0.2. The five segments are a simple probe of whether different regions of a single dense embedding carry different useful similarity signals; they are not independently trained embedding dimensions or human-interpretable code features.

\subsection{PyIBL configuration and weight updating}
Both studies use PyIBL 5.2.3.dev1 and a PyIBL agent with attributes \texttt{code} and \texttt{label}. The explicitly set parameters are base mismatch penalty 1.0 and default utility 0.5. Other Agent constructor settings retain the package defaults: noise 0.25, decay 0.5, no explicit temperature, optimized learning disabled, default-utility population enabled, and fixed noise disabled. Choices in the categorization task comprise the six category labels. The learner receives utility 1 for a correct category and 0 for an incorrect category. Unless noted, model and activation settings are held constant across conditions.

For pre-population, each sampled example is inserted into memory with its correct label. Starting from $w_j=0.2$, the implementation estimates a per-part association between similarity to the current example and whether each earlier example shares its label. For the Extreme and Large conditions it then applies an additive update $w_j\leftarrow\max(0,w_j+\alpha r_j)$, where $r_j$ is the signed Pearson association and $\alpha$ is 1.0 or 0.1, respectively. If all updated weights become zero, the implementation resets them to a small positive equal vector. No update leaves the equal weights unchanged. The updated weights are frozen during the subsequent judgment phase.

In the no-pre-population experiment, the learner instead computes associations between each new example's segment similarities to earlier judgments and the learner's earlier binary correctness utilities, then applies the Extreme rate online after each judgment. For both weight-learning procedures, weights are normalized in the similarity function, while the implementation sets the effective mismatch penalty to the base penalty multiplied by the sum of the unnormalized weights:
\[
M_{\mathrm{effective}}=M_{\mathrm{base}}\sum_{j=1}^{5}w_j.
\]
This is why the total-weight values reported in the main experiment table are substantively relevant: the experiment changes the magnitude of the mismatch penalty along with the relative segment weights. It also explains why Extreme total weights should not be mistaken for probabilities that sum to one.

The IBL predictor in the second experiment is a separate, initially empty PyIBL agent. It predicts the learner's category, receives utility according to agreement with the learner, and, when it disagrees, stores the learner's observed category. Its random seed is offset from the learner seed to avoid identical initial random choices. The Gemini predictor uses the same model family as the descriptions and receives the complete preceding trial history for that run: each snippet, the learner's guess, and whether that guess was correct. It is told no correct category after an incorrect guess. It predicts one of the six categories under a constrained JSON response schema at temperature 0. Predictor agreement is the proportion of judgments matching the simulated learner's choice; it is not category accuracy.

\subsection{API execution and reproducibility}
Text generation and LLM prediction use Vertex AI's \texttt{generateContent} endpoint with the recorded alias \texttt{gemini-2.5-flash}; embedding uses the Vertex AI prediction endpoint for \texttt{gemini-embedding-001}. The text-generation client uses Google Application Default Credentials and the \texttt{VERTEX\_PROJECT} and \texttt{VERTEX\_LOCATION} environment variables, refreshes an expired token after an authorization failure, and retries transient rate-limit or server errors with exponential backoff. The embedding client uses the same credentials and project/location configuration. The repository caches generated descriptions and vectors and records the model alias and experiment parameters in CSV/JSON artifacts. The LLM predictor made 10,000 label-prediction requests (one per judgment). A model alias does not identify an immutable service-side checkpoint, so exact reproduction also depends on future API behavior and the retained cached artifacts. The results reported here used 100 runs and 100 judgments per run, with base seed 42; full run outputs and conditions are stored under \texttt{results/description\_effect\_100x100/} and \texttt{results/extreme\_no\_pretraining\_100x100/}.

\subsection{Metrics, uncertainty, and scope}
Accuracy is the fraction of judgments matching the synthetic ground-truth category. Predictor agreement is the fraction of predictions matching the simulated learner's category choice. The first experiment reports mean accuracy across all 100 judgments and across the last 50, aggregated over 100 runs. Paired contrasts subtract each condition's run-level accuracy from its comparator's accuracy within the same run. The reported 95\% interval half-width is $1.96$ times the sample standard deviation of the 100 paired run-level differences divided by $\sqrt{100}$. These are normal-approximation intervals for simulation-run variability, not uncertainty over human participants or a random sample of real-world programs. The figure's shaded bands show one standard error of the rolling mean across runs, not a 95\% interval.

The template dataset has deterministic regularities, repeated structural patterns, a 50\% safe majority, and docstrings that reveal intended behavior. Sampling different snippets across runs does not create independent source-code templates, and pre-population excludes only exact snippet identities, not close counterparts. The study also lacks human judgments, held-out developers, and an external code benchmark. Accordingly, the results demonstrate a reproducible way to probe code representations and learning dynamics in an IBL system; they do not establish human-like cognition, human prediction accuracy, or improvement in developer learning. These limitations motivate the human validation and held-out evaluation agenda in the main text.

\subsection{Supplementary Figure 1: Similarity by bug group}
\begin{figure}[p]
\centering
\includegraphics[width=0.95\textwidth]{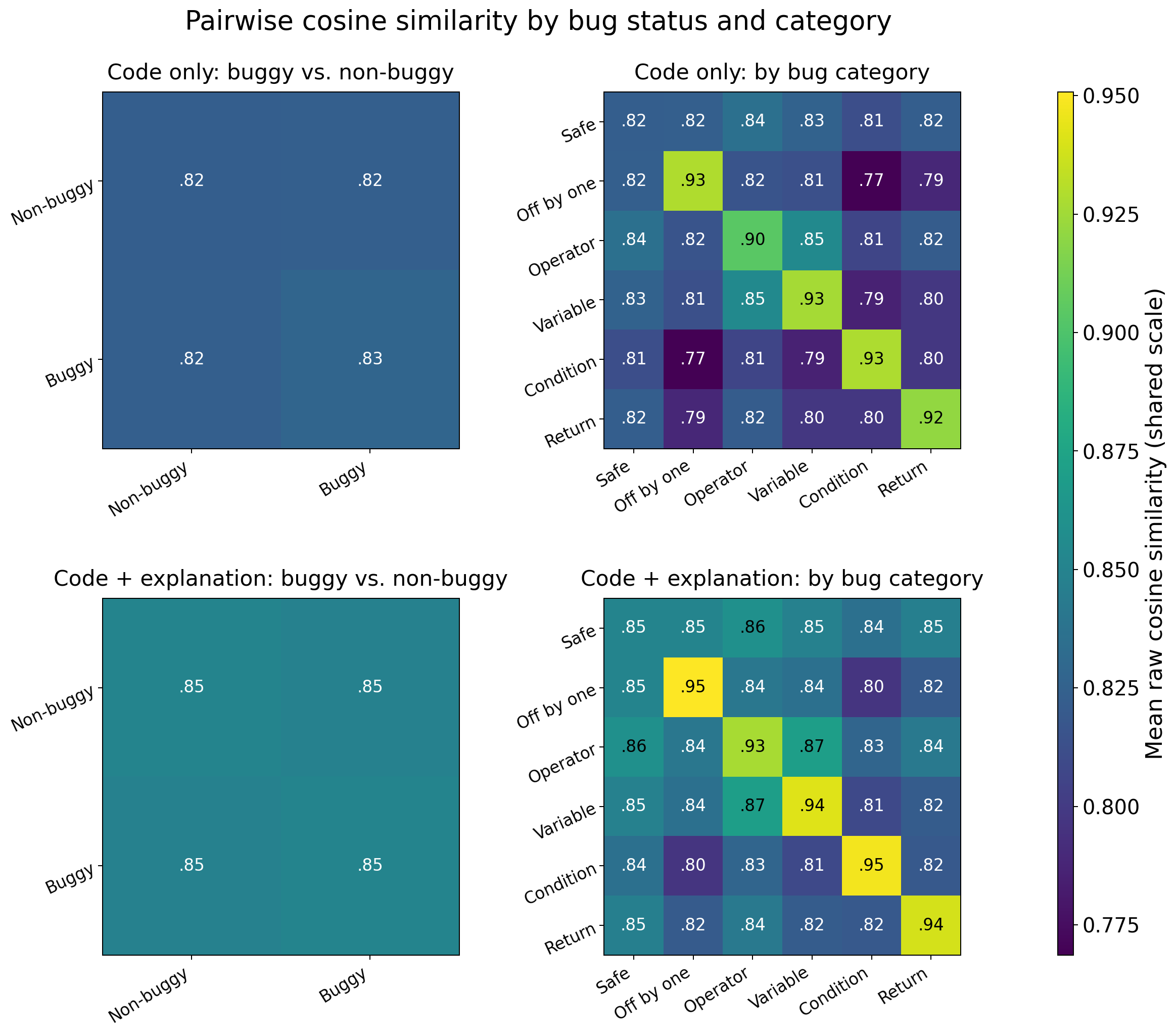}
\caption{Supplementary Figure 1. Mean raw cosine similarity among distinct pairs from 1,000 synthetic snippets. Top row: source-code embeddings. Bottom row: code-plus-explanation embeddings. Left column: non-buggy and buggy groups. Right column: six-way category comparison. Cell annotations show mean cosine rounded to two decimal places; self-pairs are excluded. All panels use the same color scale.}
\label{fig:supp-similarities}
\end{figure}

Supplementary Figure~\ref{fig:supp-similarities} visualizes the raw pairwise cosine similarities of the cached embeddings. The top row uses source-code embeddings and the bottom row uses code concatenated with generated explanations. The left column groups snippets as non-buggy (safe) or buggy (all five defect categories); the right column separates all six categories. Each cell shows the mean raw cosine similarity rounded to two decimal places. Self-pairs are excluded, including from the diagonal within-group means. A shared color scale permits direct comparison across all four panels. These are descriptive properties of this embedding model and synthetic dataset, not classification accuracy or evidence that human readers perceive the same similarities.

\paragraph{Before and after weight learning.}
Table~\ref{tab:supp-weighted-similarity} compares mean five-part PyIBL similarity for the same binary pair groups. Before learning, all five parts have equal weight 0.2. The normal condition is No update, so its weights and similarities remain at this baseline. Extreme reports the mean similarity after applying the per-run Extreme-rate weights learned from 100 pre-population examples, averaged over 100 runs and then frozen. These scores use the PyIBL cosine rescaling to $[0,1]$ and therefore are not the raw full-vector cosines shown in Supplementary Figure~\ref{fig:supp-similarities}.

\begin{table}[ht]
\centering
\small
\caption{Mean five-part PyIBL similarity before learning and after No update or Extreme pre-population weight learning.}
\label{tab:supp-weighted-similarity}
\begin{tabular}{llrrr}
\toprule
Representation & Pair group & Before (equal) & No update & Extreme \\
\midrule
Code only & Non-buggy--non-buggy & 0.9100 & 0.9100 & 0.9102 \\
Code only & Non-buggy--buggy & 0.9105 & 0.9105 & 0.9106 \\
Code only & Buggy--buggy & 0.9127 & 0.9127 & 0.9129 \\
Code + explanation & Non-buggy--non-buggy & 0.9239 & 0.9239 & 0.9240 \\
Code + explanation & Non-buggy--buggy & 0.9229 & 0.9229 & 0.9230 \\
Code + explanation & Buggy--buggy & 0.9241 & 0.9241 & 0.9242 \\
\bottomrule
\end{tabular}
\end{table}

\end{document}